# Adapting Pretrained ASR Models for Brain-to-Text Decoding

Joseph T. Costello[1], Prateeksunder C. Pinchi[2], Matthew S. Willsey[1-4,*]

[1]Departments of Neurosurgery, University of Michigan, Ann Arbor, MI, USA
[2]Departments of Biomedical Engineering, University of Michigan, Ann Arbor, MI, USA
[3]Biointerfaces Institute, University of Michigan, Ann Arbor, MI, USA
[4]Michigan Neuroscience Institute, University of Michigan, Ann Arbor, MI, USA
[*]e-mail: mwillsey@umich.edu

## Abstract

Intracortical brain-computer interfaces that transcribe text from neural activity were first introduced by cascading a phoneme decoder with a language model converting phonemes to words. However, in the field of automatic speech recognition (ASR), many decoders transcribe audio using an end-to-end encoder-decoder architecture, in which the encoder produces flexible latent representations that the decoder converts into words. We introduce Whisper-NEURAL, which adapts Whisper, an encoder-decoder ASR model pretrained on 680k hours of audio/text data, using domain adaptation and auxiliary objectives. On two public datasets (T15 and T12), Whisper-NEURAL performed comparably to previously introduced high-performing cascaded architectures. We also show that Whisper-NEURAL can be used as a language model to re-rank sentences to achieve a lower word-error rate (WER). These preliminary results, presented at Neuroscience 2026, support Whisper-NEURAL as a computationally efficient decoding pipeline that does not depend on an intermediate phoneme latent layer.

## Introduction

Intracortical brain-to-text brain-computer interfaces (BCIs) have achieved high accuracy and enabled real-time communication for people with paralysis [1,2]. The algorithm that transcribes neural features into text, the neural decoder, is critically important to highly accurate, low-latency speech transcription. The decoder in initial feasibility studies cascaded a phoneme decoder, an n-gram language model, and a large language model (LLM) to re-rank the most likely sentences [1,2]. However, a cascaded implementation may have limitations, such as a reliance on an intermediate phoneme representation and suboptimal training, since its components are trained separately rather than directly optimized to predict words.

End-to-end decoders that predict text directly from neural activity offer an alternative [3]. We propose a flexible end-to-end encoder-decoder framework that leverages pretraining on large amounts of automatic speech recognition (ASR) data. Training end-to-end (1) allows the encoder to learn language latents not restricted to phonemes and (2) allows the decoder the option to condition decoding of the latents under the learnable influence of the input neural features. Here, we implement this framework with Whisper [4], an ASR model pretrained on 680k hours of audio. We introduce Whisper-NEURAL, a decoding approach designed to (1) explore how to adapt the Whisper model to neural feature inputs while leveraging its audio pretraining; (2) adapt Whisper’s decoder to receive inputs from a general encoder of neural features using novel objective functions; and (3) use the Whisper-NEURAL decoder, which is conditioned on neural activity, as a language model to rescore candidate sentences.

This pre-print represents our work as it was presented at Neuroscience 2026 with a subsequent update.

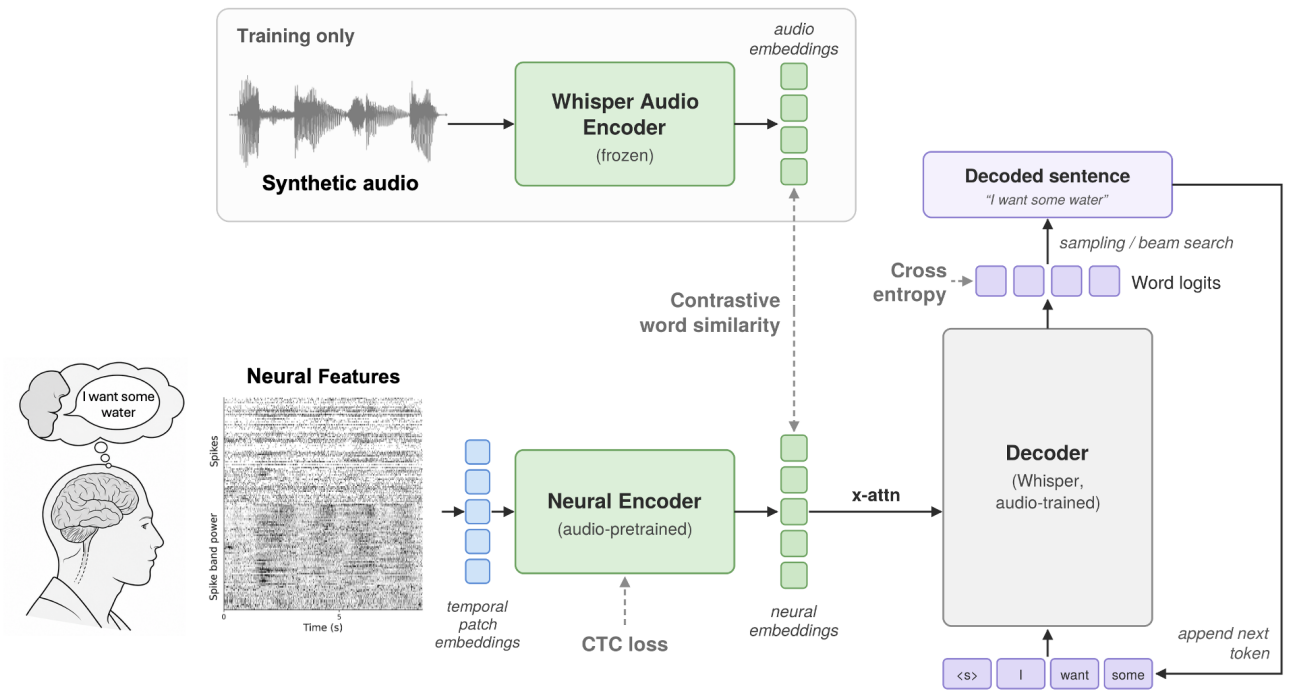

**Figure 1. Whisper-NEURAL decoding architecture.** Whisper's audio front end was replaced with a linear patch embedding of neural features, and the model was trained with the decoder cross-entropy loss plus two auxiliary losses: a neural-audio contrastive loss and a phoneme CTC loss.

## Methods

### Datasets

We used two public intracortical datasets of attempted speech from BrainGate2 participants T15 [2] (256 electrodes; four arrays in ventral and dorsal 6v, 55b, and area 4) and T12 [1] (we used the 128 electrodes of the two area 6v arrays). Sentences were drawn primarily from the Switchboard corpus. Threshold crossings and spike-band power were computed in 20 ms bins. Separate decoders were trained for each participant. Data augmentation was used to regularize decoder training. The last 10% of trials from each training day were held out for model selection and hyperparameter tuning. Word-error rate (WER) was reported on the public validation split, which is a distinct, held-out set used only for evaluation (not for model selection or parameter tuning). For T12, reported validation split results come from the subset of days included in the (unused) public test split, which is a small difference from our SfN results where the performance was reported from all available validation days.

For data scaling, decoders were trained on the five most recent recording days plus increasing numbers of earlier days and tested on those original five days’ validation sentences.

### Decoding architectures

***Cascaded decoder.*** The baseline was a transformer phoneme decoder trained with a connectionist temporal classification (CTC) loss, whose phoneme probabilities were converted into words by CTC beam search with a 5-gram language model, implemented as described in [5].

***Whisper-NEURAL.*** To adapt Whisper small (244M parameters, 119M trainable) [4] to neural features, we replaced the spectrogram and two-layer convolutional front end with a single-layer linear patch embedding that projected 14 20-ms neural bins (280 ms) to one encoder input vector every 20 ms. The front end, encoder, and decoder cross-attention layers were fine-tuned with a token-level cross-entropy loss ($L_{\text{CE}}$), while the remaining decoder weights were frozen. We then used two auxiliary loss objectives: neural-audio contrastive and phoneme CTC loss.

***Neural-audio contrastive loss.*** To encourage latents (encoder outputs, decoder inputs) to converge to the pre-trained decoder’s input space, we used the Kokoro text-to-speech model to synthesize audio from the transcript for each training sentence, input it into the pretrained Whisper audio encoder, and averaged the latents at each timepoint within each word to form audio word embeddings. Neural word embeddings were formed by training a separate encoder head to predict the timings of each word and averaging the latents at each timepoint within the time interval for each word. An InfoNCE loss ($L_{\text{audio}}$) encouraged each neural word embedding to match its audio word embedding against 16 negative examples.

***Phoneme CTC loss.*** To encourage robust phoneme representations, a two-layer, multilayer perceptron phoneme head on an intermediate encoder layer was trained with CTC loss ($L_{\text{CTC}}$). The full training objective was

$$L = L_{\text{CE}} + \lambda_{\text{CTC}} L_{\text{CTC}} + \lambda_{\text{audio}} L_{\text{audio}} \tag{1}$$

and the $\lambda$ hyperparameters were tuned as discussed above.

***Sentence scoring using phoneme probabilities.*** For Whisper-NEURAL models with a CTC head, CTC probabilities were incorporated into the Whisper-NEURAL prediction. At inference, the Whisper-NEURAL decoder generated 20 candidate sentences by beam search. Each candidate was re-ranked by a weighted sum of its decoder log probability and the CTC log-likelihood of phonemes from the candidate sentence under the phoneme probabilities predicted by the intermediate phoneme head, marginalized over alternative pronunciations (from the 5-gram lexicon [5]).

### Language model scoring

Candidate sentences from brain-to-text decoders are commonly rescored by LLMs trained only on text [1,2]. The Whisper-NEURAL decoder is itself a text model with the added advantage of being conditioned on input neural features that can be used to rescore candidate sentences. To test this function, we used the cascaded decoder to produce up to 100 candidate sentences per trial, and then each candidate’s score combined the cascaded decoder’s score from a traditionally used LLM (OPT-6.7B or Qwen3.5-4B) and Whisper-NEURAL log probabilities (computed by teacher forcing) and a word-count penalty. For each combination of language-model scorers, we grid-searched the rescoring and word-count weights separately on held-out training trials. For ensembles, the candidates of up to five cascaded decoders trained with different seeds were pooled and scored with their mean CTC score. To compare language models with different tokenizers, we report word-level perplexity of the true sentences.

## Results

### Cascaded vs. Whisper-NEURAL decoding

Training Whisper-NEURAL from a randomly initialized encoder with the cross-entropy loss alone yielded high word error rates (Fig. 2a). Initializing from the audio-pretrained Whisper encoder substantially reduced WER. Aligning neural and audio word embeddings with the contrastive loss and encouraging phoneme representations with the auxiliary CTC loss yielded the best Whisper-NEURAL performance with respect to WER. With these objectives combined, the WER from Whisper-NEURAL was 6.7% for T15 and 13.5% for T12 and compared favorably to the transformer-based cascaded decoder WER of 7.1% for T15 and 17.6% for T12. We note that these results come from training on 90% rather than 100% of the public datasets of [1] and [2].

To assess data scaling, we trained decoders on increasing numbers of training days and evaluated each on the same five days (one example split) (Fig. 2b). Both the cascaded and Whisper-NEURAL decoders showed qualitatively similar improvements with additional training data. Of note, we introduce a model labeled “Cascaded, Whisper pretrained encoder” which is the same as the previously described transformer-based cascaded decoder, except that the phoneme decoder is learned from the audio-pretrained Whisper encoder.

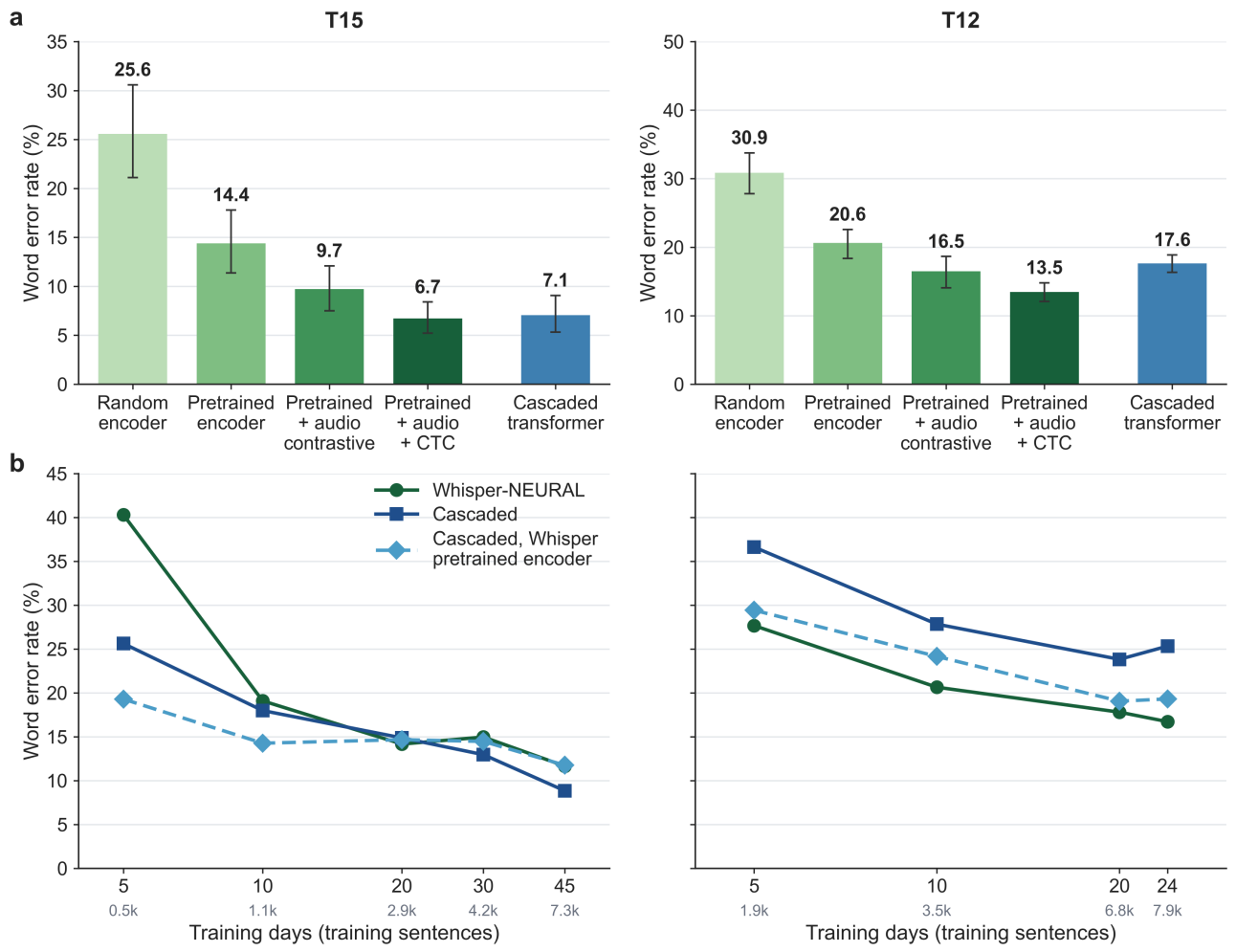

**Figure 2. Whisper-NEURAL vs. cascaded decoder performance.** (a) WER for T15 (left) and T12 (right) as pretraining and auxiliary losses are added to Whisper-NEURAL (green), compared with the cascaded decoder (blue). Error bars, 95% CI. (b) Word error rate versus number of training days for one example split evaluated on five days. The dark blue cascaded model is the cascaded transformer-based model (as previously described) and the light blue is the pretrained Whisper encoder that replaces the transformer in the cascaded model.

### Whisper-NEURAL as a language model with neural context

Candidate sentences from brain-to-text decoders are typically rescored with text-only LLMs, which cannot access the neural activity that produced the input sentences. Because the Whisper-NEURAL decoder is a language model that cross-attends to neural latents, it can score candidates using both linguistic context and neural evidence (Fig. 3a). On T15, rescoring the cascaded decoder’s (transformer-based) candidates with Whisper-NEURAL reduced WER from 7.1% to 5.4%, outperforming rescoring with OPT-6.7B (6.3%) or Qwen3.5-4B (6.6%) despite using 27-fold fewer parameters than OPT (Fig. 3b). Combining Whisper-NEURAL and OPT scores yielded the lowest error (5.2% WER; 79.0% of sentences correct), indicating that the two scorers may capture partly complementary information.

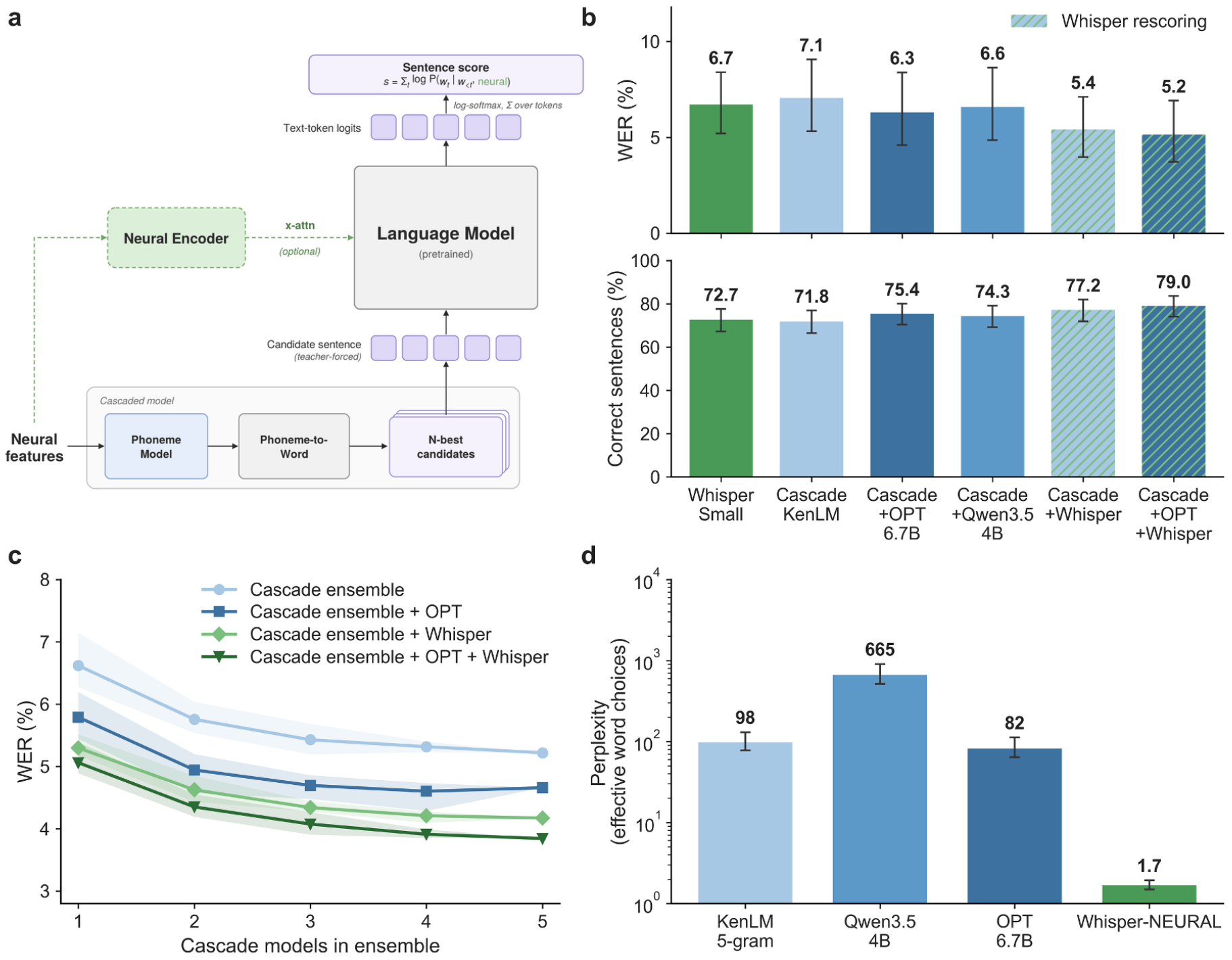

**Figure 3. Neural context improves language model scoring of candidate sentences.** (a) Candidate sentences from the cascaded decoder (transformer-based) are scored by a pretrained language model, either a text-only LLM or Whisper-NEURAL which is conditioned on neural activity through cross-attention to the neural encoder. (b) WER (top) and percentage of correctly decoded sentences (bottom) for T15 with text-only LLM rescoring (OPT-6.7B, Qwen3.5-4B), Whisper-NEURAL rescoring (hatched), or both. (c) WER versus number of cascaded decoders in the ensemble, with and without rescoring. (d) Word-level perplexity of each language model on the true sentences (log scale). On all plots error bars show a 95% CI.

The benefit of neural context persisted when candidates were pooled across an ensemble of cascaded decoders (Fig. 3c). With five ensembled decoders, Whisper-NEURAL rescoring reduced WER from 5.2% to 4.2%. OPT alone yielded 4.7% WER, and combining OPT with Whisper-NEURAL further reduced WER to 3.8%, showing a potential benefit of ensembling both the decoders and the LLMs used to rescore.

To quantify how strongly neural context constrains word predictions, we computed word-level perplexity on the true sentences (Fig. 3d). Perplexity can be interpreted as the effective number of words the model is choosing between at each position. Perplexity fell from 82 for OPT-6.7B to 1.7 for Whisper-NEURAL, a reduction of approximately 5.6 bits per word. This shows that neural context substantially narrows the set of plausible words.

## Improving performance with tuned training settings

After Neuroscience 2026, further hyperparameter tuning (e.g., learning rate, loss weights) and an adjusted input time window of 4 20-ms bins (instead of 14 bins) yielded additional improvements. The tuned Whisper-NEURAL reached 5.08% and 5.67% WER for the T15 public validation and test sets, respectively. These models were also trained on 100% rather than 90% of the training split, for closer comparison with previously published decoders.

## Discussion

We introduce Whisper-NEURAL, an approach that adapts an end-to-end, audio-pretrained speech recognition model for intracortical brain-to-text decoding. Because it does not require an explicit phoneme decoder, this approach may be less reliant on brain areas with a robust phoneme representation. Furthermore, the auxiliary objective functions may allow the use of other non-Whisper encoders, such as encoders trained only on neural data. By using the Whisper-NEURAL decoder as an LLM to rescore decoded sentences, we also show that conditioning an LLM on neural features improves sentence rescoring.

## Acknowledgements

This work was funded by the Department of Neurosurgery, University of Michigan Medical School. We thank all participants and their families who generously volunteer their time for participation in BCI clinical trials.

## Competing Interests

University of Michigan Health is a site in ‘Connect-One: Early Feasibility Study’ (NCT07357428) sponsored by Paradromics, Inc. M.S.W.’s lab has a funded research agreement with Paradromics, Inc. J.T.C. is a paid consultant for Blue Arbor Technologies, Inc.

# Appendix:

## Original Neuroscience 2026 Abstract

The abstract submitted to Neuroscience 2026 ahead of the meeting is available at:

https://www.sfn.org/-/media/SfN/Documents/NEW-SfN/Meetings/Neuroscience-2026/Abstracts-and-Sessions/Abstract-PDFs/SFN26_Abstracts-PDF-LB_final.pdf

This paper describes the updated work that was presented at the conference with a new representative abstract.